# An experimental methodology for the simultaneous determination of total electron emission yield and surface potential of insulators under low-current electron irradiation

A.M. Cavalca de Almeida[1,2], M. Belhaj[1], N. Fil[2]

[1] DPHY, ONERA, Université de Toulouse, 31000, Toulouse, France

[2] CNES, 18 av. Edouard Belin, 31401 Toulouse CEDEX, France

Corresponding author: M. Belhaj Mohamed.Belhaj@onera.fr

## ABSTRACT

The total electron emission yield (TEEY) of insulating materials may change during electron irradiation as charge accumulates in the material. Short electron pulses limit the incident electron fluence but may still modify the yield, particularly when a high beam current is required for a sufficient signal-to-noise ratio. We present a method for the continuous and simultaneous determination of both the TEEY and the irradiation-induced surface potential. The sample is electrically floating, and its potential is monitored using a Kelvin probe located outside the vacuum chamber. The TEEY is calculated from the potential measured under two initial polarization conditions. Incident currents of a few picoamperes allow the initial stages of irradiation to be investigated. The method is first tested on an electrically floating copper sample and the results are compared with those obtained by conventional current measurements, and is subsequently applied to Kapton polyimide. The results show the evolution of the TEEY with cumulative incident charge.

## I. INTRODUCTION

Electron-induced electron emission is of importance in vacuum devices, in multipactor discharges[1], and the electrical charging of spacecraft surfaces[2]. The total electron emission yield (TEEY), denoted by $\sigma$, is the ratio of the total number of emitted electrons to the number of incident electrons. It is the sum of the secondary-electron yield $\delta$ and the backscattered-electron yield $\eta$:

$$\sigma = \frac{I_E}{I_i} = \delta + \eta \tag{1}$$

The experimental determination of the TEEY of conducting materials is well established. The incident and sample currents are measured under conditions in which the sample or its surroundings are maintained at a defined potential, and the emitted-electron current is obtained from current conservation[3]. The situation is different for dielectric materials. Recent experimental studies have therefore introduced dedicated charge-neutralization and collector-based procedures for insulating samples[4,5]. Electron irradiation establishes a charge state which depends on the incident-electron energy, the irradiation history, and the electrical properties of the material. As a consequence, the TEEY may vary during its measurement[6–9]. A conventional yield measurement does not, in general, provide a simultaneous determination of this charge state. The measured yield may therefore be assigned to an irradiation condition without knowledge of the extent to which charging has already modified the emission process.

Two effects of charging must be distinguished: (1) The electric field in the vacuum modifies the landing energy of primary electrons and the trajectories of emitted electrons, (2) within the dielectric, accumulated charge and its electric field may modify the secondary-electron transport and possible escape[9–13].

Pulsed electron beams are commonly used to limit charging during TEEY measurements on insulators[5,8,14–16]. Reducing the pulse duration may require increasing the incident current to maintain a sufficient signal-to-noise ratio. Changes in yield have been reported at very low incident electron fluences[14,15].

The proposed method simultaneously and continuously measures the TEEY and surface potential during electron irradiation at incident currents of a few picoamperes. The low incident current allows the initial yield and its subsequent evolution with cumulative incident charge to be analysed. The incident-charge interval over which a change in yield becomes detectable depends on the experimental uncertainty[17].

The proposed method extends the non-contact electrostatic arrangement described in Ref. 18. A Kelvin probe outside the vacuum chamber monitors the potential during irradiation[19]. An electrode system at the electron-gun exit was developed both to blank the incident beam and to establish the initial polarization of the electrically floating sample and sample holder. The proposed measurement methodology and experimental protocol are described in Sec. II. In Sec. III, our method is first validated on copper and then applied to a dielectric, Kapton polyimide.

# II. EXPERIMENTAL PRINCIPLE AND METHODS

## A. Measurement principle

The total emission yield generally exhibits two crossover energies, $E_{C1}$ and $E_{C2}$, at which $\sigma = 1$ (see FIG. 1). For incident energies between these two values, electron emission exceeds the primary-electron flux ($\sigma > 1$) and the net charging tendency is positive. For energies outside this interval, $\sigma < 1$ and the net charging tendency is negative. The yield and the landing energy may themselves change during irradiation[9,12] owing to changes in the surface potential and to internal charging effects[9,11,20,21].

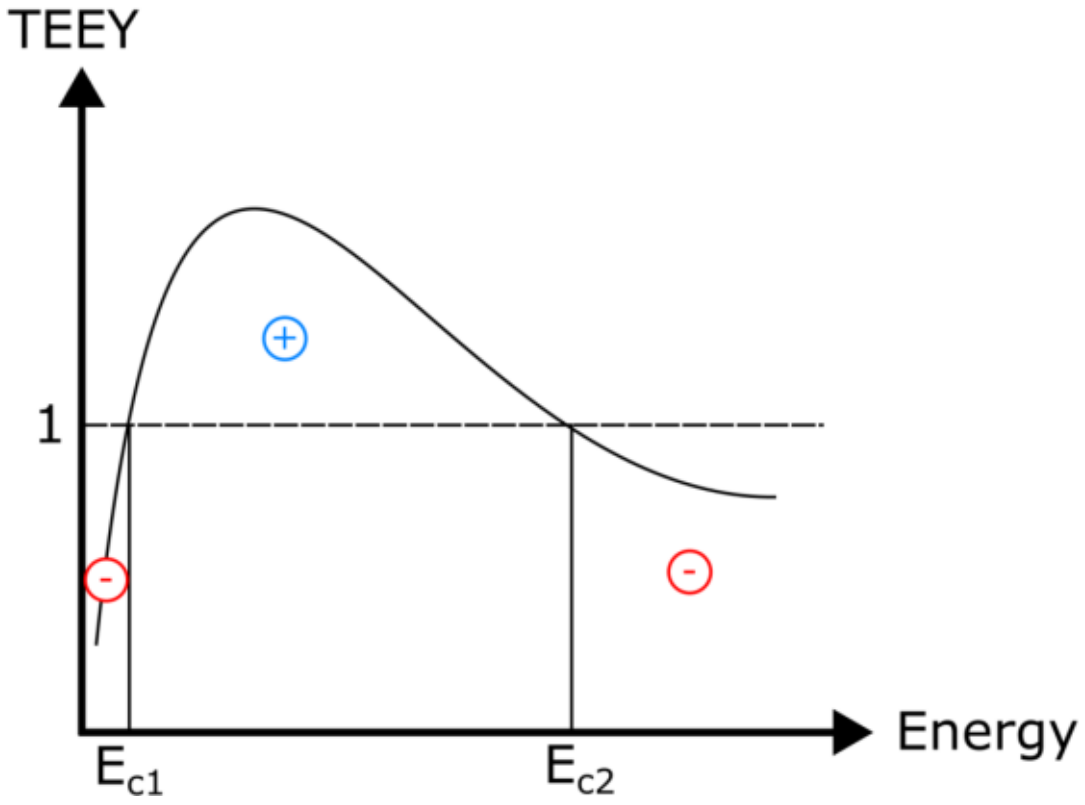

FIG. 1. Schematic total electron emission yield as a function of incident-electron energy, indicating the two crossover energies and the corresponding charging regimes.

Let $I_i$ and $I_E$ denote the magnitudes of the incident and total emitted electron currents, respectively. Let $Q_p$ denote the net charge accumulated by the sample. For a perfectly electrically isolated sample-sample holder assembly, charge conservation gives

$$I_i = \frac{dQ_p}{dt} + I_E \tag{2}$$

The total emitted current comprises the secondary and backscattered contributions. From the current balance, the instantaneous TEEY may therefore be written as

$$\sigma(t) = 1 - \frac{1}{I_i}\frac{dQ_p}{dt} \tag{3}$$

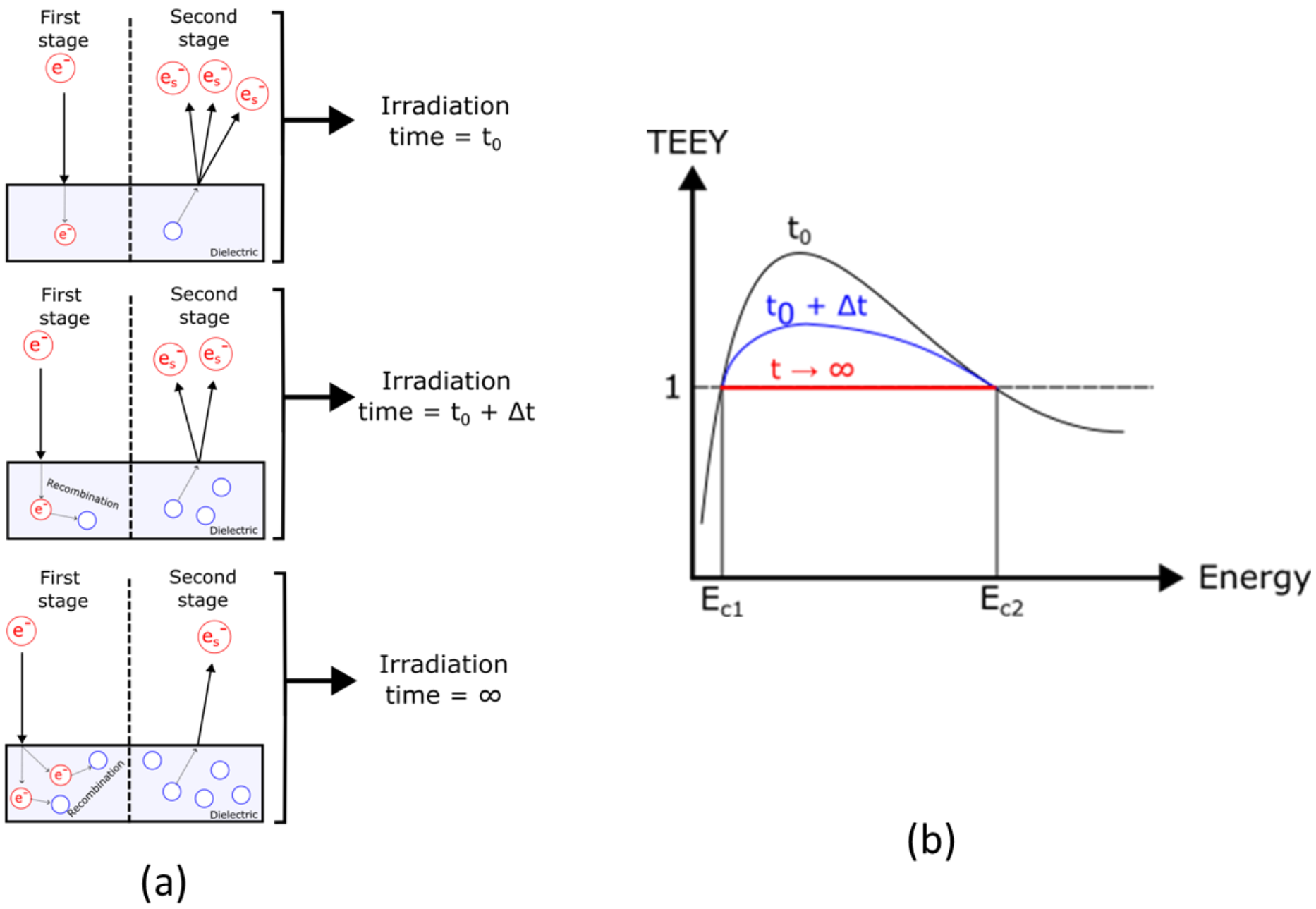

FIG. 2. (a) Schematic representation of primary-electron interaction, secondary-electron transport, and charge trapping during successive stages of irradiation. (b) Schematic modification of the TEEY characteristic of an insulating sample after successive electron irradiations.

At the onset of irradiation ($t = t_0$), the yield of an initially uncharged sample corresponds to its intrinsic TEEY. As charge accumulates, the interaction of secondary electrons with trapped charges may reduce their mean free path and escape probability, resulting in a progressive decrease in the TEEY[10–12] ($t = t_0 + \Delta t$).

The stationary condition $dQ_p/dt = 0$ gives $I_E = I_i$ and $\sigma = 1$. This self-regulation mechanism has been discussed by Cazaux[10] ($t = \infty$).

Let $V_s$ denote the surface potential relative to the vacuum chamber and C the capacitance of the floating assembly. The variation $\Delta V_s = V_s(t) - V_s(t_0)$ is related directly to the change in $Q_p$:

$$Q_p(t) - Q_p(t_0) = -C \, \Delta V_s \tag{4}$$

The incident current can be determined by positively polarizing the sample to recollect emitted electrons, as in conventional electron-emission measurements[3,4,8]. Let $V_0$ denote the potential under this reference condition and $\Delta V_0$ its variation from the onset of irradiation. When recollection is complete,

$$I_i = -C \, \frac{dV_0}{dt} \; ; \; I_i - I_E = -C \, \frac{dV_s}{dt} \tag{5}$$

Combining the two expressions in (5) eliminates C and gives

$$\sigma(t) = 1 - \frac{dV_s/dt}{dV_0/dt} \tag{6}$$

Equation (6) gives the instantaneous TEEY from the potential derivatives.

FIG. 3 illustrates the expected evolution of $\Delta V_0$ and $\Delta V_s$ as functions of the cumulative incident charge $Q_i$. For both conducting and dielectric materials, $\Delta V_0$ is expected to vary linearly with $Q_i$ under complete electron recollection. In the absence of charging-induced modifications of electron emission, and at a given landing energy, the emitted electron current $I_e$ remains constant. Consequently, $\Delta V_s$ is also expected to vary linearly with $Q_i$, as indicated by the blue dashed line in FIG. 3. However, when the accumulated charge becomes sufficient to modify electron emission and hence $I_E$, $\Delta V_s$ deviates from linearity and tends towards a saturation value as the TEEY approaches unity.

The purpose of the present method is to determine these two characteristics, $\Delta V_0(Q_i)$ and $\Delta V_s(Q_i)$, experimentally. The incident charge $Q_{limit}$ denotes the onset of a detectable change in TEEY relative to its initial value.

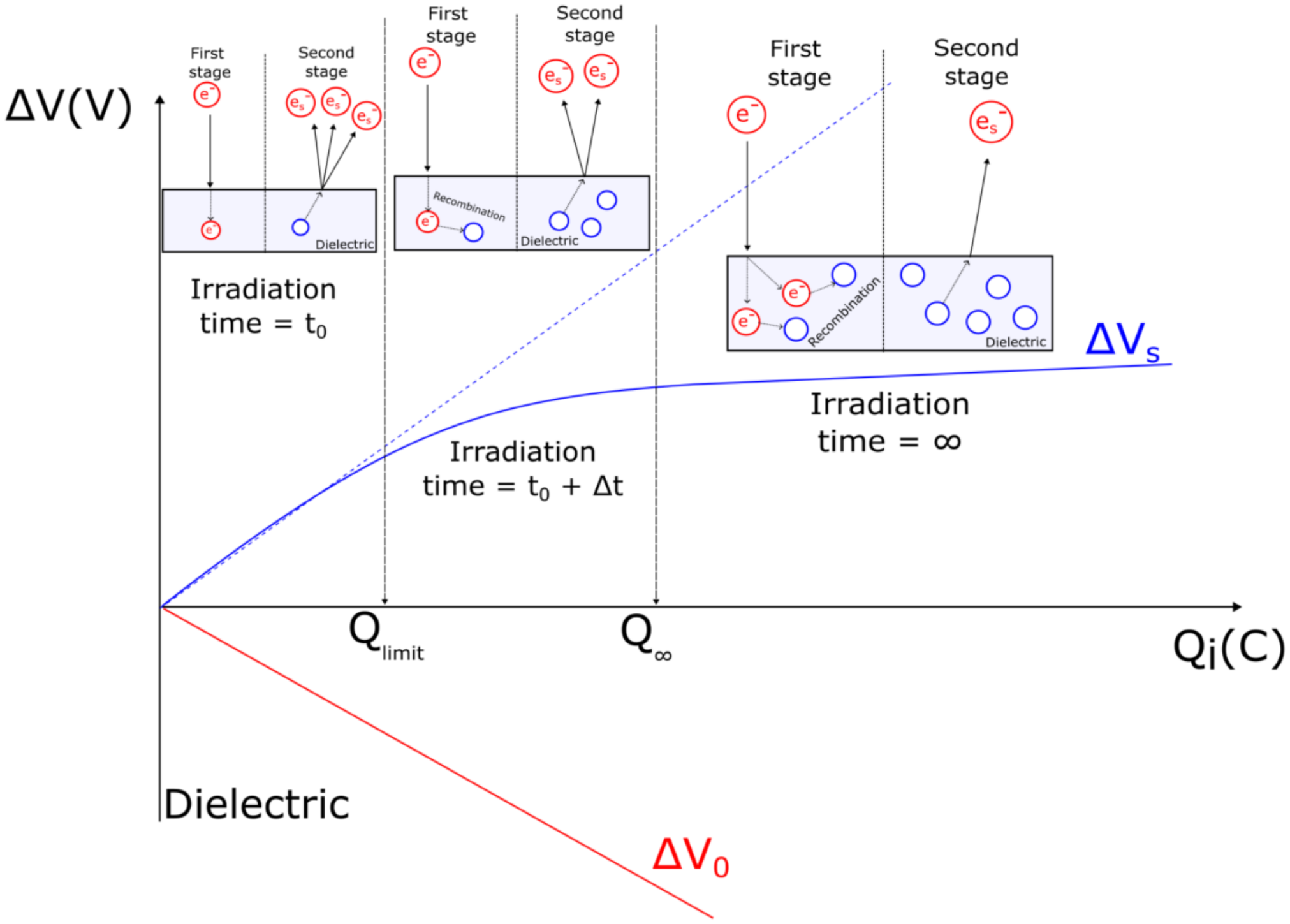

FIG. 3. Schematic of the variation of the sample surface potential and the incident-charge reference potential as functions of cumulative incident charge.

## B. Experimental arrangement

The experimental arrangement is shown in FIG. 4. The electrically isolated sample holder is connected to an external reference electrode. Let $V_s'$ denote the potential induced on the metallic sample holder and the probe plate. $V_s'$ is measured by a Kelvin probe, following Ref. 18.

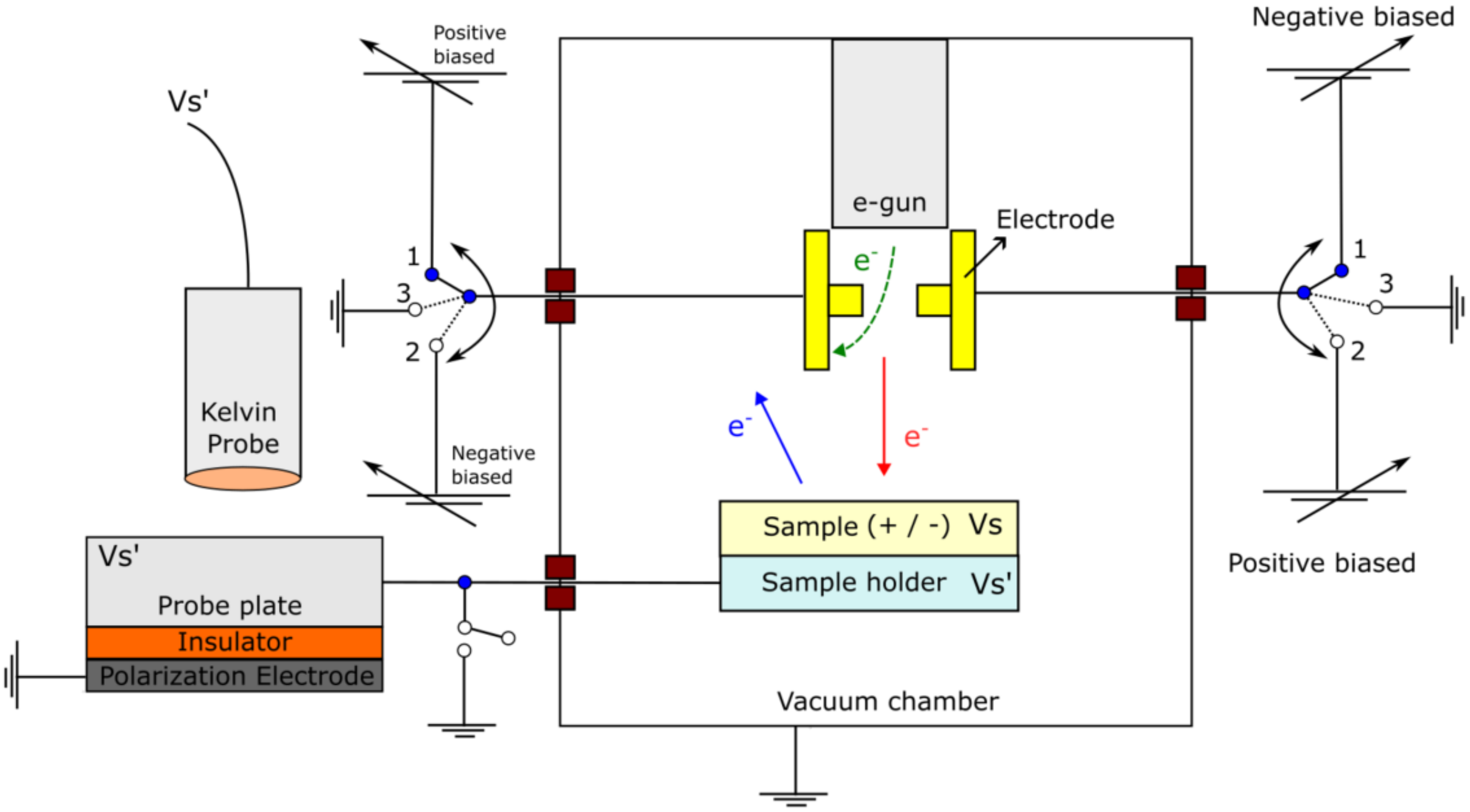

FIG. 4. Schematic diagram of the experimental arrangement, including the electron gun, beam-interception electrode, electrically isolated sample and sample holder, and external Kelvin probe.

A beam-interception electrode is installed immediately downstream of the electron gun. Its geometry and bias conditions were examined prior to construction using the Spacecraft Plasma Interaction System (SPIS)[22]. The calculations were undertaken to establish conditions for interception of the primary beam over the electron-energy range investigated in this work. In the calculation shown in Fig. 5, the two electrode elements were biased at −1500 and +50 V, respectively. The calculated trajectories for electrons of 2000 eV indicate interception by the electrode structure before the beam reaches the sample. The calculation thus supports the choice of the operating voltages used during beam preparation.

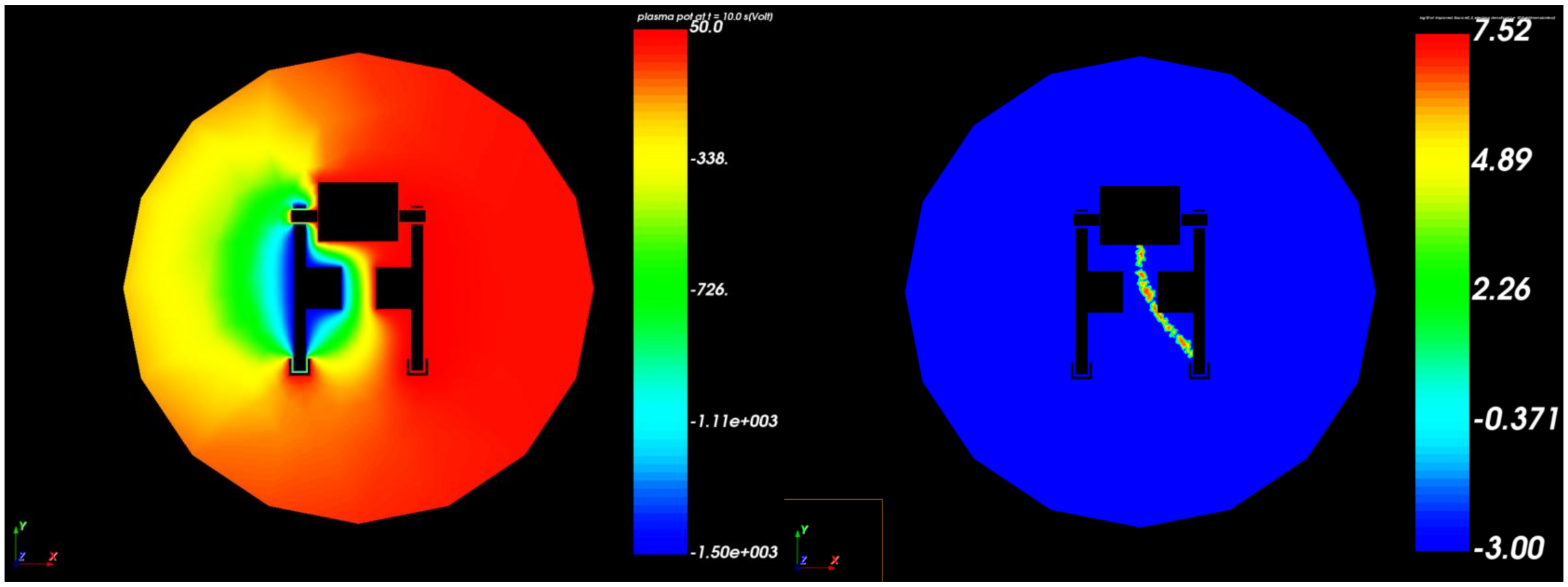

FIG. 5. Calculated electrostatic potential (left) and electron trajectories (right) in the beam-interception electrode configuration, using SPIS.

While this electrode is biased to suppress the flux reaching the sample, the gun operating point is adjusted to provide the prescribed incident current. The incident current was initially calibrated using a standard procedure by connecting the probe plate to a measuring system similar to that described in Ref. 18. The electrode also induces the initial polarization of the electrically isolated sample and sample holder. Once the desired conditions are established, its bias is removed, initiating the irradiation and the associated potential measurements.

The preparation and initiation of a measurement comprise four operations:

(i) The sample, sample holder, and Kelvin-probe reference electrode are grounded, establishing an initial potential close to that of the chamber ($V_s' = 0$).

(ii) The beam-interception electrode is biased so that electrons emitted by the gun do not reach the sample ($V_s' = 0$).

(iii) The sample and sample holder are disconnected from ground and left electrically floating while the beam-interception electrode remains biased ($V'_s = 0$).

(iv) The beam-interception electrode is grounded, thereby initiating irradiation. A polarization is then induced on the sample/sample holder/probe plate by electrostatic induction. $V_s'$ is negative with respect to the vacuum chamber if the electrode was positively biased and positive if the interception electrode was negatively biased. This initial potential is thus established at the onset of irradiation.

Two initial polarizations are employed. In one configuration ($V_s' > 0$), the emitted electrons are recollected and the slope of the potential variation is used to determine the incident-current reference. In the other ($V_s' < 0$), emitted electrons are permitted to escape. The potential transients are measured under the same nominal beam conditions and evaluated within the experimentally established recollection limits.

For the incident-current reference, only the positive-potential interval in which recollection is considered complete is used. The lower limit adopted in the present measurements is +27 V[23].

For the TEEY measurement, only the negative-potential interval in which recollection is negligible is used. The upper limit is −9 V for the present geometry and irradiation conditions[23].

The floating potential was measured with a Trek Model 323 Kelvin probe coupled to a Trek Model 323 electrostatic voltmeter. The method was first applied to copper, for which current-based TEEY measurements provide an independent reference, and subsequently to Kapton polyimide, whose TEEY is expected to evolve with irradiation-induced charging. Between successive measurements on Kapton, a neutralization procedure comprising ultraviolet illumination and electron irradiation was applied to reduce residual charging[24]. The procedure was intended to reproduce a comparable initial electrical state; complete removal of all deeply trapped charge is not assumed. The effectiveness of the discharge procedure was monitored in real time by measuring the surface potential with the Kelvin probe. This constitutes a further advantage of the present method.

## C. Measurement procedure

At each nominal primary-electron energy, two potential transients $\Delta V_0$ and $\Delta V_s$ are measured under different initial polarization conditions. Their derivatives give the incident and net charging currents according to Eq. (5). The initial negative and positive polarizations induced by the electrode are approximately −50 and +50 V, respectively. Since the sample potential changes during irradiation, the effective landing energy is given by

$$E_{land} = E_0 + eV_s \tag{7}$$

Even without electron irradiation, the potential of the electrically isolated circuit varies because of finite electrical insulation. The natural-discharge potential $V_{amb(t)}$ *is given by*

$$V_{amb}(t) = A.exp(-\frac{t}{\tau_{fast}}) + B.exp(-\frac{t}{\tau_{slow}}) \tag{8}$$

The amplitudes and time constants are fitting parameters for each of the two polarizations, positive and negative.

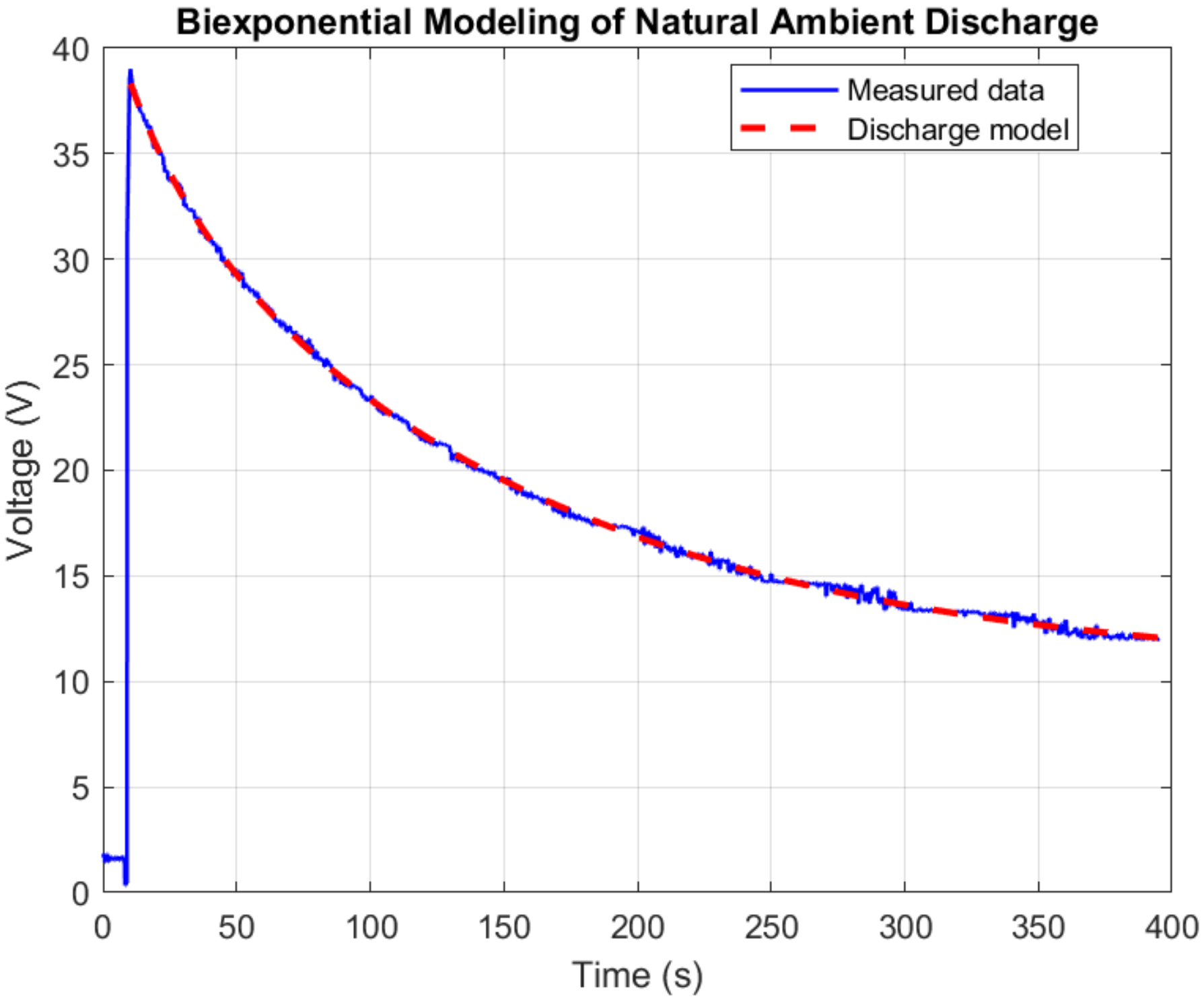

FIG. 6. Measured background-potential relaxation under positive-polarization conditions and corresponding biexponential fit.

FIG. 6 compares the background transients with the fitted functions for positive polarization. The fitted background derivatives were subsequently used to correct the irradiation measurements. The correction was evaluated separately for the two initial polarizations.

The irradiation-induced potential derivative is obtained by subtracting the natural-discharge derivative from the measured derivative. The uncertainty of this subtraction limits the minimum measurable current and the precision of the TEEY. Improved electrical insulation of the floating assembly increases the precision of the measurement and permits the use of progressively lower incident currents.

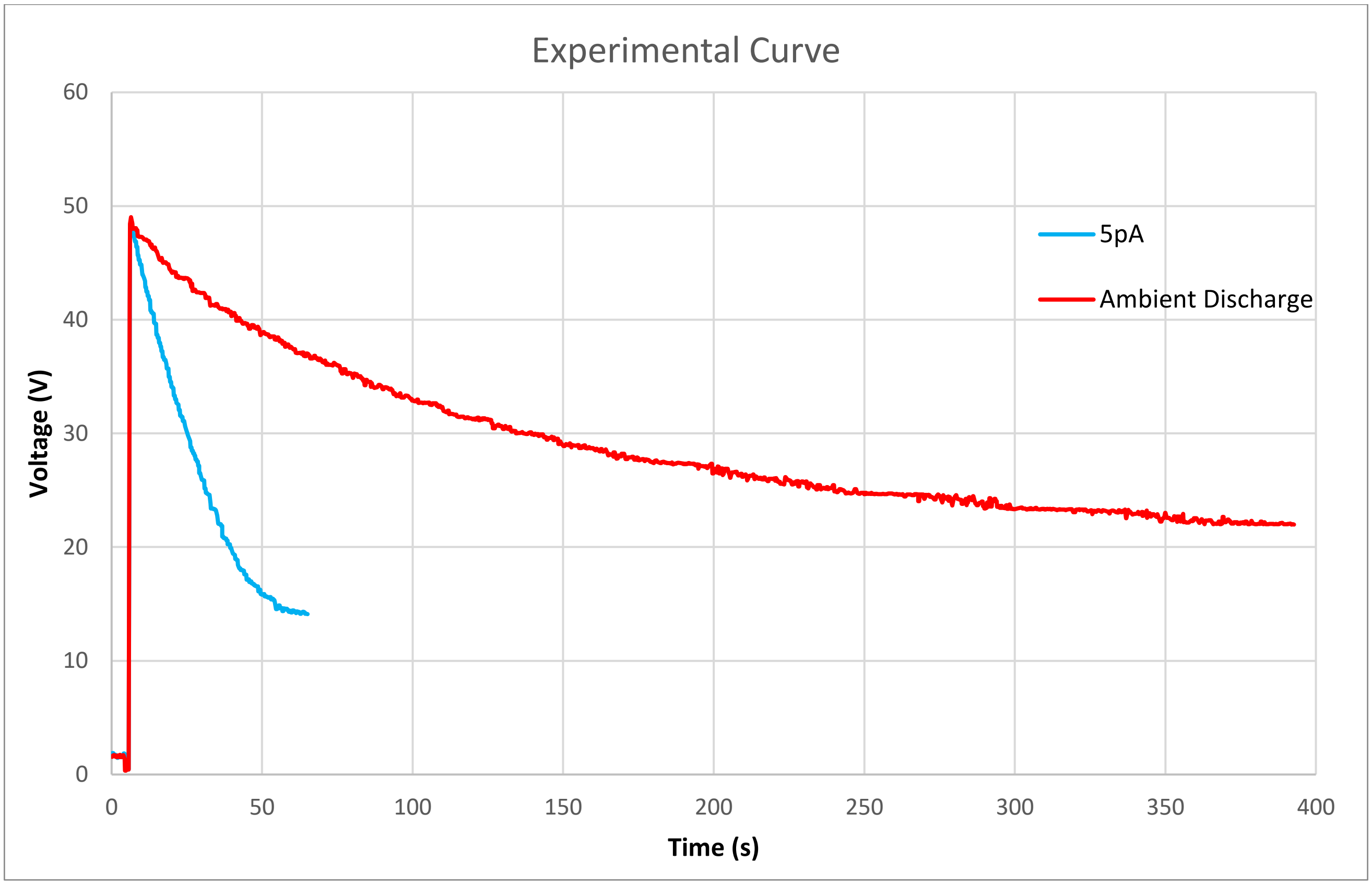

FIG. 7. Potential variation recorded for Kapton at 250eV during a test of the minimum detectable incident current.

FIG. 7 illustrates the sensitivity obtained at 250 eV. A beam current of 5 pA produces a measurable potential variation, and under the conditions investigated a current of approximately 1 pA was resolved above the background. These results establish the feasibility of irradiation at picoampere currents. At such currents, the charge delivered during a prescribed observation interval is correspondingly reduced, permitting the earliest accessible variation of the TEEY to be examined before the charge levels typical of many pulsed measurements are reached.

The correction for natural discharge is given by

$$g(V_{amb}(t)) = \frac{dV_{amb}}{dt} \tag{9}$$

Let $g(\mathrm{V})$ denote the signed natural-discharge rate at potential V, obtained from the corresponding fit without irradiation.

The corrected potential derivative $a_{corr}$ is obtained by subtracting $g(V_j)$ from the measured derivative.

$$a_{corr} = \frac{dV_0 \; or \; dV_s}{dt} - g(V_{amb}) \tag{10}$$

The corrected TEEY is obtained from

$$\sigma(t) = 1 - \frac{a_{s,corr}(t)}{a_{0,corr}} \tag{11}$$

The reference slope is evaluated over the potential interval for which secondary electrons are fully recollected ($\mathrm{V}_s' > 27$ V). The electron-emission slope is obtained from the interval for which recollection is negligible ($V_s'$ < -9 V). Only these calibrated ranges are retained in evaluating the total yield.

## III. RESULTS AND DISCUSSION

### A. Metallic reference sample

The first experiments were carried out on copper exposed to ambient air for several months, a conducting reference sample for which conventional current measurements of TEEY are available and in which internal space-charge effects characteristic of dielectrics are not expected. Comparison with the conventional method provides a test of the proposed TEEY measurement procedure and of the background correction independently of a pronounced dielectric surface-potential variation.

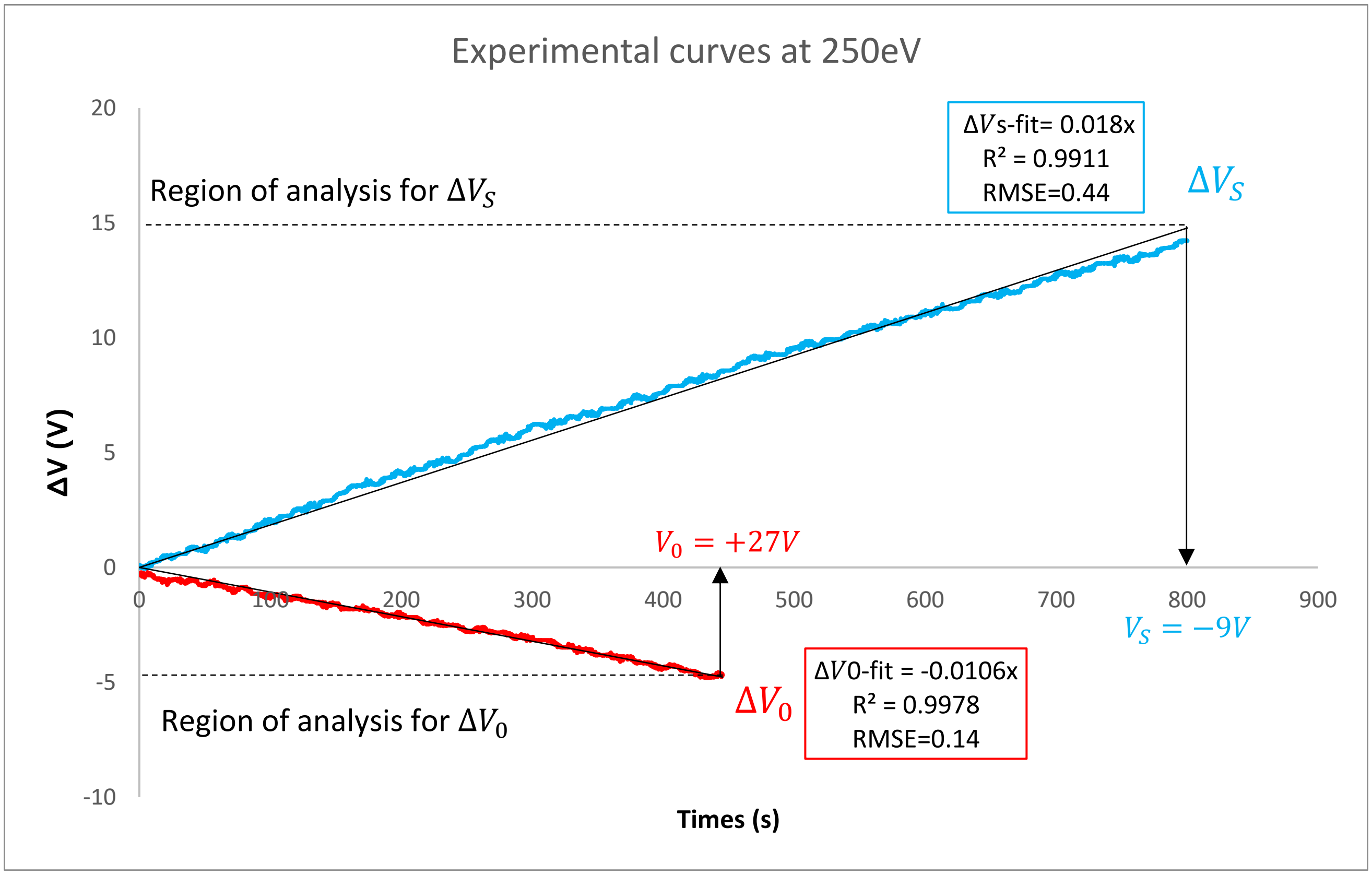

FIG. 8. Potential transients for the incident-current reference and electron-emission measurements on copper at 250eV.

The two potential transients obtained at 250 eV are shown in FIG. 8. Their approximately linear variation over the selected time interval permits the total emitted current to be evaluated from the respective fit slopes using Eq. (11). A stable slope also provides an experimental check that no substantial evolution of the copper yield is resolved over the incident-charge interval examined.

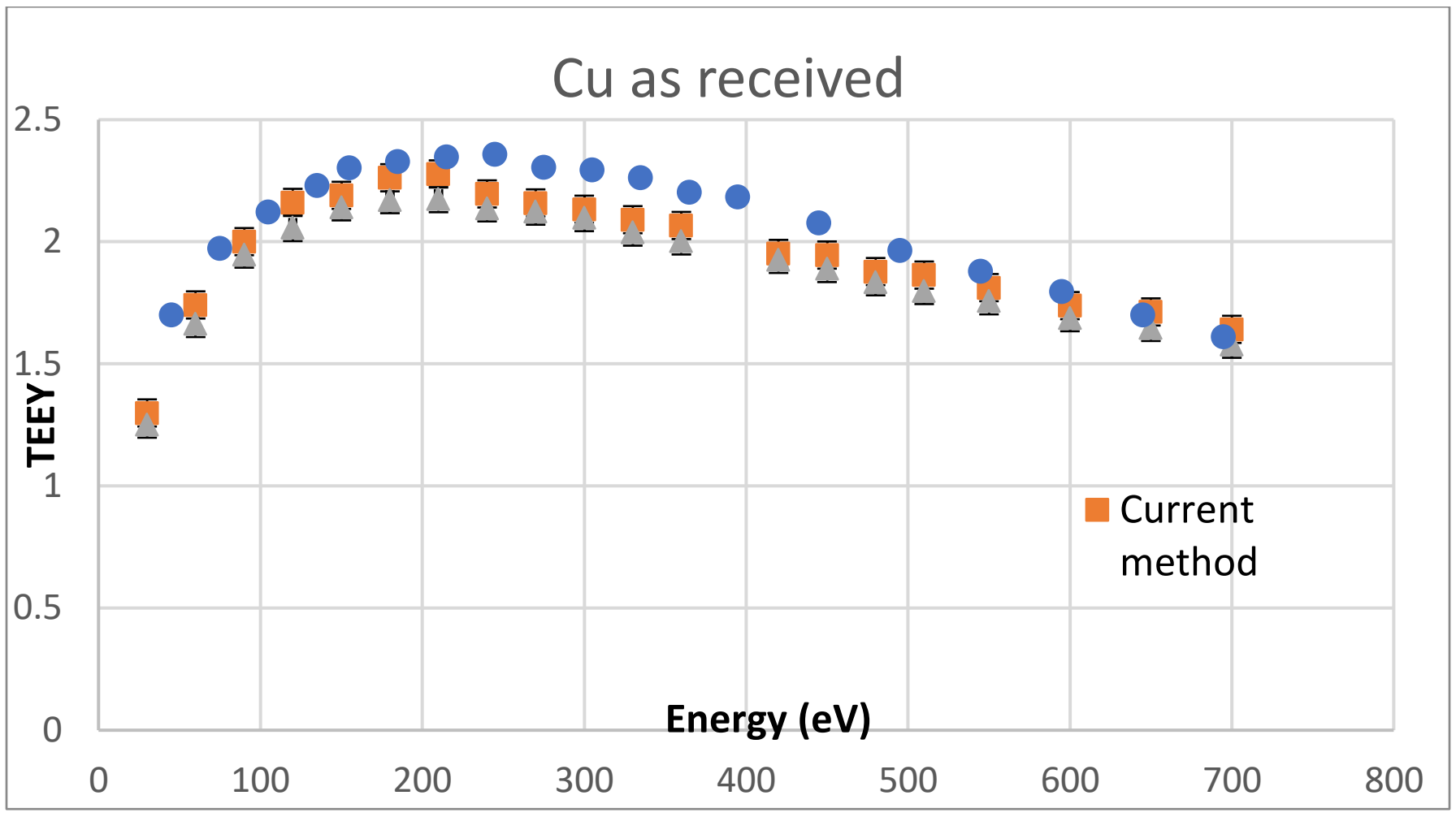

FIG. 9. TEEY of copper determined by conventional sample current measurements, the previous Kelvin-probe method[18], and the present continuous-irradiation procedure.

The TEEY of copper determined by the present procedure is compared in FIG. 9 with measurements obtained from the conventional sample-current method as well as from the earlier Kelvin-probe arrangement[18]. The measurements concern copper previously exposed to the atmosphere; the aim of the comparison is to test the consistency between methods on the same class of sample rather than to establish a yield characteristic of a pure copper surface.

The similar energy dependence obtained by the three procedures, within the experimental scatter, validates the measurement principle. The influence of cumulative incident charge was also examined. For a metal, a constant rate of potential variation corresponds to a yield that remains approximately constant during irradiation, once the change in landing energy, as given by Eq. (7), has been taken into account.

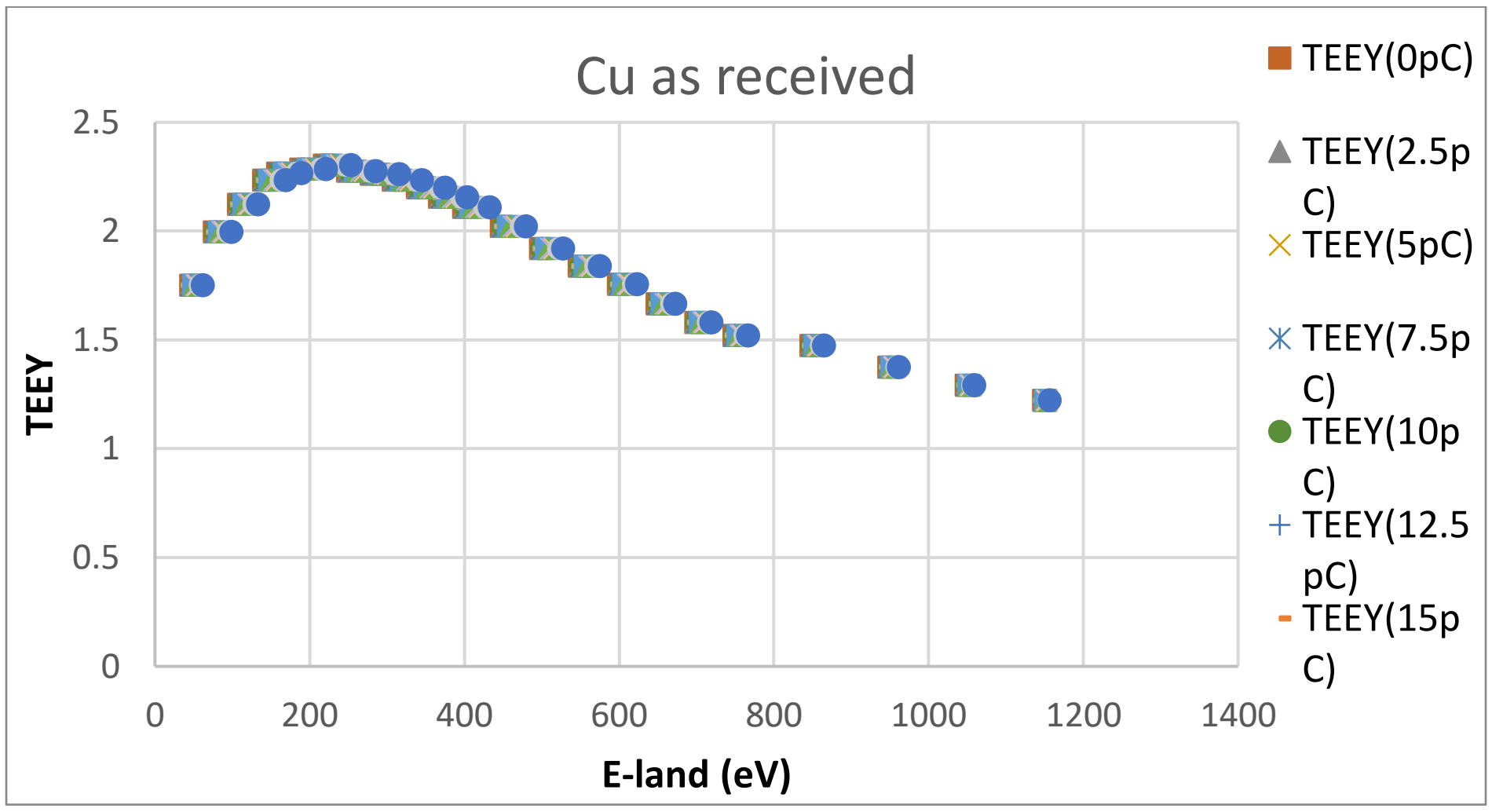

FIG. 10. Total electron emission yield of as-received copper as a function of electron landing energy and cumulative incident charge.

FIG. 10 presents the yield obtained from successive portions of the potential traces. The small changes in the apparent abscissa may reflect changes in the sample potential and hence in the landing energy, according to Eq. (7). No appreciable dependence of the copper TEEY on cumulative incident charge was observed over the interval investigated, within the experimental precision.

## B. Dielectric

The dielectric used was a Kapton sample, 127 μm thick and metallized on the rear surface, supplied by DuPont®. As in the case of copper, its surface had been exposed to ambient air for several months before use. The sample was introduced into the vacuum chamber as received. No particular in situ treatment, such as ion sputtering, was performed to remove the hydroxide and hydrocarbon contamination layer presumed to have formed on the surface. The measured TEEY values therefore cannot be regarded as representative of a pure Kapton surface.

As expected from Fig. 3, the irradiation-induced potential variation is approximately linear over the usable interval, $V_s' > 27$ V (see FIG. 11). The corresponding slope gives the incident current independently of the dielectric charging transient. On the other hand, the potential recorded under electron-emission conditions is generally nonlinear. This distinction from a linear behaviour is the experimental signature of the effect of internal charging on the TEEY. A function was fitted to the transient to determine its time derivative at successive irradiation times.

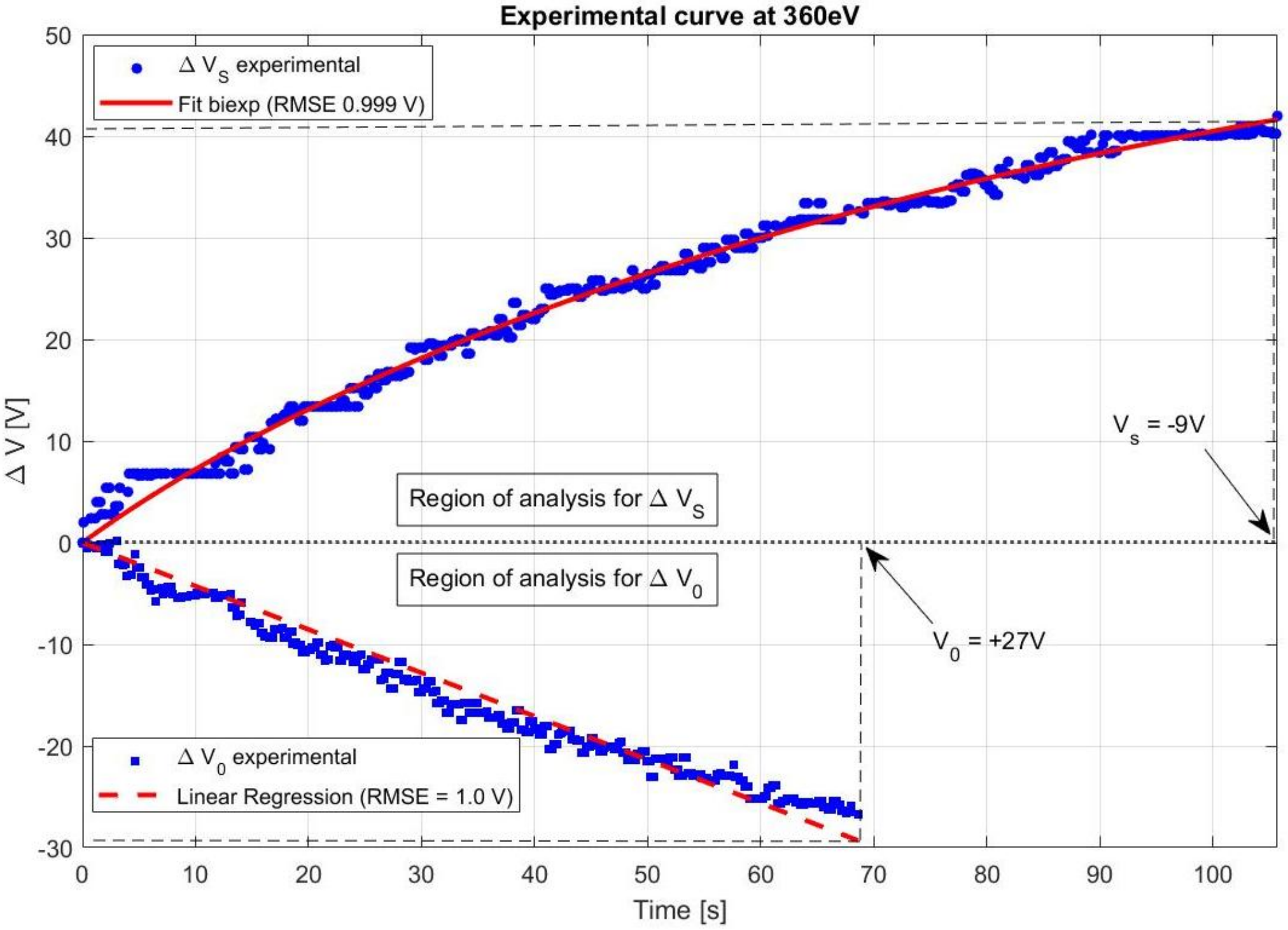

FIG. 11. Potential transients for the incident-current reference and electron-emission measurements on Kapton at 360eV.

The background-corrected reference $\Delta V_0$ was fitted by linear regression to obtain the incident-current reference slope at each primary-electron energy. The potential transient recorded under electron-emission conditions, ΔVs, was fitted by a biexponential function after subtracting the natural discharge background. The irradiation time is then converted into cumulative incident charge through the reference current, allowing the same data to be expressed as $\sigma(Q_i)$.

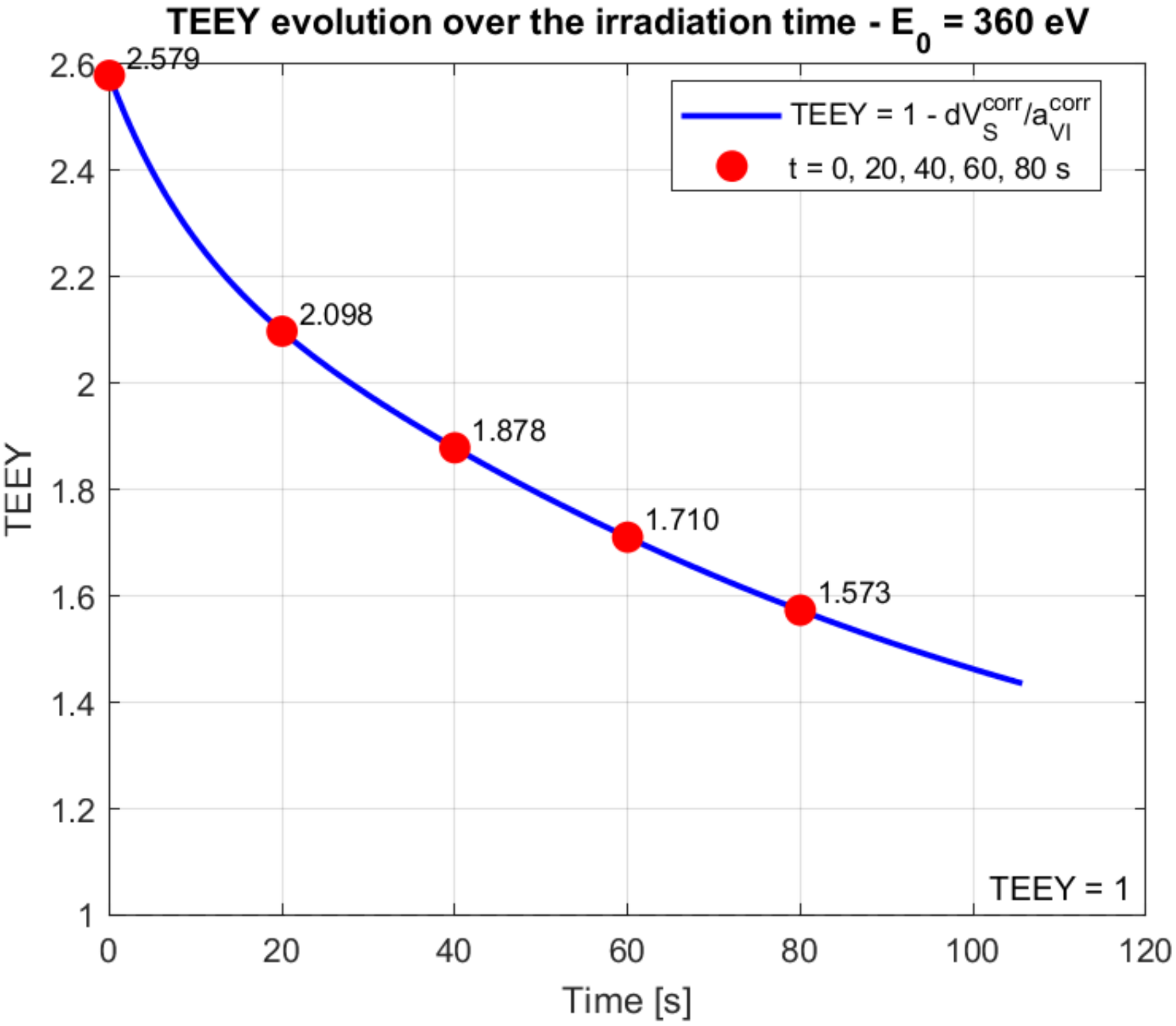

FIG. 12. Evolution of the total electron emission yield of Kapton during continuous electron irradiation at 360 eV.

At a nominal energy of 360eV, Fig. 12 shows a decrease in TEEY from 2.579 at the beginning of irradiation to 1.573 at 80s. This decrease is consistent with the influence of accumulated charge on electron emission. The yield tends towards unity, but the stationary value is not reached within the measurement interval restricted to $V_s' < -9$ V.

Fig. 13 shows the TEEY curves of Kapton at successive cumulative incident charges. The changes in TEEY at 2.5 and 5pC relative to the initial value are small compared with those at higher charges. Under the present experimental conditions, no significant variation in TEEY could be resolved for cumulative incident charges below 5 pC. and the TEEY values obtained between 0 and 5 pC as characteristic of the intrinsic emission of the Kapton surface investigated.

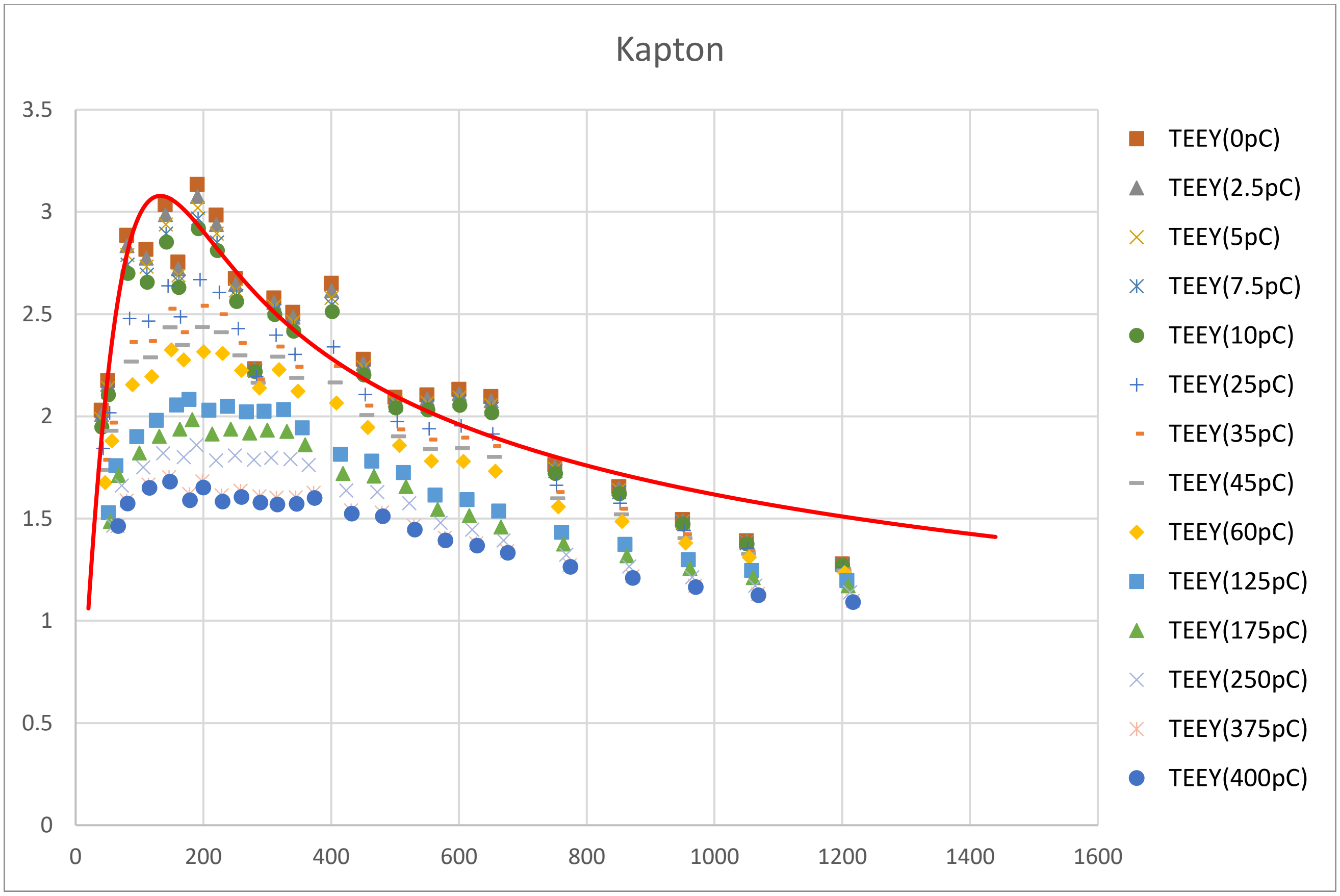

FIG. 13. Measured total electron emission yield characteristics of Kapton at successive cumulative incident charges. The red line is a guide to the eye.

FIG. 13 illustrates the actual evolution of TEEY in Kapton based on experimental data. The experimental method developed in this work permits such yield characteristics to be determined under continuous irradiation at very low incident electron currents densities. The derivative of the measured signal allows us to extract the decrease in TEEY of dielectric materials as a function of the injected charge, thereby experimentally confirming the theoretical behavior presented in FIG. 2 and enabling the determination of the intrinsic TEEY values of dielectric materials.

It should be recalled that these measurements were performed under the condition < -9 V. The observed decrease cannot therefore be attributed to external charging effects (recapture of emitted secondary electrons), but rather to internal charging effects, namely the interaction of secondary electrons with trapped positive charges. As expected, the higher the TEEY, and hence the amount of positive charge injected into the material, the more rapid the decrease in TEEY.

## IV. CONCLUSIONS

An experimental methodology and the associated technique have been developed for the simultaneous determination of the total electron emission yield and the surface potential of insulating materials during continuous electron irradiation. The use of incident currents of the order of a few picoamperes allows the emission characteristic to be examined from the initial stages of irradiation, without the need for short electron pulses. The evolution of the yield can thus be followed as a function of cumulative incident charge, together with the associated variation in surface potential.

The method was validated on copper with a comparison with conventional sample-current measurements and with our previous Kelvin-probe method. No appreciable dependence of the copper yield on cumulative incident charge was observed over the range investigated. In contrast, the measurements on Kapton revealed a clear decrease in yield with increasing cumulative incident charge. The changes observed at the lowest incident charges were minimal compared with those observed at higher incident charges.

The principal advantage of the method is that it permits the initial emission characteristic of a dielectric surface to be distinguished from its subsequent modification by charging. It thus provides a means of investigating provides a means of extending such investigations the influence of irradiation-induced charging on electron emission under controlled irradiation conditions.

The validation of this new methodology paves the way for further investigations and material characterization, particularly for materials exhibiting high TEEY and for which conventional measurements are particularly difficult, such as $Al_2O_3$. The method has also shown promising results for the characterization of thick dielectric samples. Future work will focus on extending the methodology to other dielectric materials and extracting relevant physical properties.

Further improvements in the present method may be achieved essentially in two respects: first, by reducing the leakage currents in the floating electrical system, thus allowing the use of lower incident beam currents; and second, by extending the dynamic range and improving the sensitivity of the non-contact measurement of the electrical potential, or of the associated electric field, thereby improving the signal-to-noise ratio.

## ACKNOWLEDGMENTS

*This work was supported by the joint CNES-ONERA research project PIC MULTIPACTOR.*